\pdfoutput=1
\documentclass[letterpaper,twocolumn,10pt]{article}

\usepackage{usenix-2020-09}
\usepackage[compact]{titlesec}

\usepackage{tikz}
\usetikzlibrary{arrows.meta,positioning,shapes.geometric,fit,calc}
\usepackage{tabularx}
\usepackage{subcaption}
\usepackage{caption}
\usepackage{algorithm}
\usepackage[noend]{algpseudocode}
\usepackage{xspace}
\usepackage{times}
\usepackage{pifont}
\usepackage{latexsym}
\usepackage[export]{adjustbox}
\usepackage{hyperref}
\usepackage{multirow}
\usepackage{array}
\usepackage{comment}
\usepackage{url}
\usepackage{xurl}
\usepackage[normalem]{ulem}
\usepackage{mdwlist}
\usepackage{amsmath}
\usepackage{amsfonts}
\usepackage{amsthm}
\usepackage{booktabs}
\usepackage{centernot}
\usepackage{fancyvrb}
\usepackage{listings}
\usepackage{alltt}
\usepackage[ampersand]{easylist}
\usepackage{fancybox}
\usepackage{graphicx}
\usepackage[skins,listings]{tcolorbox}
\usepackage{xcolor}
\usepackage{cite}
\usepackage{verbatim}
\usepackage{mathtools}
\usepackage[framemethod=tikz]{mdframed}
\usepackage{enumitem}

\usepackage{makecell}
\usepackage{threeparttable}
\usepackage{placeins}
\usepackage{float}
\usepackage{needspace}
\usepackage{framed}
\usepackage{etoolbox} % needed by \ifstrempty in the custom defn environment

\hypersetup{pdfstartview=FitH,pdfpagelayout=SinglePage}
\newenvironment{packeditemize}{
\begin{itemize}
  \setlength{\itemsep}{0.3pt}
  \setlength{\parskip}{2pt}
  \setlength{\parsep}{0pt}
}{\end{itemize}}

\newcolumntype{C}[1]{>{\centering\arraybackslash}m{#1}}
\newcolumntype{R}[1]{>{\raggedleft\arraybackslash}m{#1}}
\newcolumntype{L}[1]{>{\raggedright\arraybackslash}m{#1}}

\newtcolorbox[auto counter]{policybox}[2][]{
    colback=gray!4,
    colframe=black!65,
    boxrule=0.6pt,
    arc=1.5pt,
    left=4pt,
    right=4pt,
    top=4pt,
    bottom=4pt,
    title=\textbf{Box~\thetcbcounter: #2},
    #1
}

\definecolor{reqboxblue}{RGB}{28,35,105}
\definecolor{reqboxbg}{RGB}{248,248,255}
\newtcolorbox{requirementbox}{
    colback=reqboxbg,
    colframe=reqboxblue,
    boxrule=0.8pt,
    arc=1.2mm,
    left=4pt,
    right=4pt,
    top=3pt,
    bottom=3pt,
    before skip=0.6em,
    after skip=0.7em
}

\definecolor{codeblue}{rgb}{0,0,1}
\definecolor{codegreen}{rgb}{0,0.6,0}
\definecolor{codegray}{rgb}{0.5,0.5,0.5}
\definecolor{codepurple}{rgb}{0.58,0,0.82}
\definecolor{backcolour}{rgb}{0.95,0.95,0.92}
\definecolor{nocolor}{rgb}{1,1,1}

\definecolor{red}{rgb}{0.6,0,0}
\definecolor{blue}{rgb}{0,0,0.6}
\definecolor{green}{rgb}{0,0.8,0}
\definecolor{cyan}{rgb}{0.0,0.6,0.6}
\definecolor{lightgray}{gray}{0.98}
\definecolor{lightblue}{rgb}{0.13,0.67,0.8}
\definecolor{lightorange}{RGB}{255,247,230}
\definecolor{keywordcolor}{RGB}{94,20,64}
\definecolor{bluekeywords}{rgb}{0,0,1}
\definecolor{greencomments}{rgb}{0,0.5,0}
\definecolor{redstrings}{rgb}{0.64,0.08,0.08}
\definecolor{xmlcomments}{rgb}{0.5,0.5,0.5}
\definecolor{types}{rgb}{0.17,0.57,0.68}
\definecolor{KWColor}{RGB}{0,0,255}
\definecolor{AnnotationColor}{RGB}{0,137,180}
\definecolor{BlackColor}{RGB}{0,0,0}
\definecolor{CommentColor}{rgb}{0.12,0.38,0.18}
\definecolor{StringColor}{rgb}{0.06,0.10,0.98}
\definecolor{darkred}{rgb}{0.65,0,0}
\definecolor{lightgrey}{rgb}{0.8,0.8,0.8}
\definecolor{marmalade}{RGB}{193,101,18}
\definecolor{peach}{RGB}{250,217,193}
\definecolor{lime}{RGB}{220,237,193}

\lstdefinestyle{model-spec}{
  showspaces=false,
  showtabs=false,
  tabsize=2,
  columns=flexible,
  keepspaces=true,
  language={Java},
  numbers=left,
  xleftmargin=1.2em,
  basicstyle=\ttfamily\footnotesize,
  commentstyle=\color{CommentColor}\ttfamily\footnotesize,
  stringstyle=\color{CommentColor},
  escapeinside={/*@}{@*/},
  numberstyle=\scriptsize\color{gray},
  showstringspaces=false,
  upquote=true,
  framexleftmargin=1.5em,
  keywords={channels, params, signals, loop, Input, Inference},
  keywords=[2]{ms, px, kbps, s},
  keywords=[3]{default},
  keywordstyle=\color{BlackColor}\bfseries,
  keywordstyle=[2]\color{codeblue},
  keywordstyle=[3]\color{red},
  moredelim=[il][\color{darkgray}]{$$},
}

\newcommand{\code}[1]{\texttt{\small #1}}

\mdfdefinestyle{background}{
  backgroundcolor=lightorange,
  innerrightmargin=0cm,
  innertopmargin=-0.1cm,
  innerbottommargin=-0.10cm,
  leftmargin=0cm,
  roundcorner=2pt
}

\mdfdefinestyle{tracebox}{
  backgroundcolor=lightorange,
  linecolor=black,
  linewidth=0.4pt,
  roundcorner=2pt,
  innertopmargin=0.55em,
  innerbottommargin=0.55em,
  innerleftmargin=0.8em,
  innerrightmargin=1.5em,
  skipabove=0pt,
  skipbelow=0pt
}

\usepackage[textsize=tiny,textwidth=0.6in]{todonotes}
\newcommand{\sys}{\textsc{Clasp}\xspace}
\newcommand{\subsysA}{\textsc{Clasp-Base}\xspace}
\newcommand{\subsysB}{\textsc{Clasp-Fast}\xspace}

\AtBeginDocument{%
}

\newcounter{defn}[section]
\renewcommand{\thedefn}{\arabic{section}.\arabic{defn}}

{}
{}

{}

{}

\IfFileExists{t1zi4.fd}{%
  \DeclareRobustCommand{\vcfont}{\fontfamily{zi4}\selectfont}%
}{%
  \DeclareRobustCommand{\vcfont}{\ttfamily}%
}
\makeatletter
\lst@CCPutMacro\lst@ProcessOther{"2A}{%
  \raisebox{0.38ex}[0pt][0pt]{*}%
}\@empty\z@\@empty
\makeatother
\renewcommand{\code}[1]{{\vcfont\small #1}}
\newcommand{\pool}{\textsc{ClaspPool}\xspace}
\newcommand{\apifn}[1]{{\vcfont\footnotesize\textcolor{vcFunc}{\textbf{#1}}}}
\newcommand{\apiflag}[1]{{\vcfont\footnotesize\textcolor{vcFlag}{\textbf{#1}}}}
\newcommand{\cmark}{\ding{51}}
\newcommand{\cmarkb}{\ding{52}}
\newcommand{\xmark}{\ding{55}}

\floatstyle{plain}
\newfloat{codelisting}{t}{lop}
\floatname{codelisting}{Listing}
\definecolor{vcId}{HTML}{1F2937}      % Crisp dark charcoal for identifiers & params
\definecolor{vcFunc}{HTML}{1E40AF}    % Academic navy blue for ClaspPool APIs
\definecolor{vcFlag}{HTML}{6D28D9}    % Deep violet for semantic flags & constants
\definecolor{vcKw}{HTML}{0F766E}      % Deep slate-teal for C keywords & types
\definecolor{vcCmt}{HTML}{2E6B40}     % Classic muted forest-sage for // comments
\definecolor{vcSec}{HTML}{334155}     % Crisp dark slate for spec section headers
\definecolor{vcNum}{HTML}{94A3B8}     % Subtle silver-slate for line numbers
\definecolor{algOneBg}{HTML}{F3E8FF}  % Soft lavender highlight for one-sided HW ops
\definecolor{algTwoBg}{HTML}{E0F2FE}  % Soft sky-blue highlight for two-sided SW/IPC ops
\makeatletter
\newcommand{\StateDiffOne}[1]{%
  \State \begingroup\setlength{\fboxsep}{0pt}%
  \hspace{-2pt}\colorbox{algOneBg}{\makebox[\dimexpr\linewidth-\ALG@tlm+2pt\relax][l]{\hspace{2pt}\strut #1\hspace{2pt}}}%
  \endgroup}
\newcommand{\StateDiffTwo}[1]{%
  \State \begingroup\setlength{\fboxsep}{0pt}%
  \hspace{-2pt}\colorbox{algTwoBg}{\makebox[\dimexpr\linewidth-\ALG@tlm+2pt\relax][l]{\hspace{2pt}\strut #1\hspace{2pt}}}%
  \endgroup}
\newcommand{\algcmt}[1]{\hfill{\scriptsize\textcolor{vcCmt}{\itshape // #1}}}
\makeatother

\newcommand{\vcsechdr}[1]{\noindent\hspace{2pt}{\fontsize{6.8}{8.6}\selectfont\vcfont\color{vcSec}\textbf{#1}}\par\kern 1pt}
\lstdefinestyle{claspspec}{
  language=C,
  basicstyle=\fontsize{6.7}{8.4}\selectfont\vcfont\color{vcId},
  numbers=none,
  xleftmargin=2pt,
  framexleftmargin=0pt,
  keywordstyle=\color{vcKw}\bfseries,
  commentstyle=\color{vcCmt}\itshape,
  morekeywords={size_t,uint32_t,claspResult_t,claspPool_t,
                claspPoolConfig_t,claspMrMode_t,clasp_mr_t,
                ibv_pd,ibv_mr},
  emph={[1]claspPoolCreate,claspPoolDestroy,claspPoolAlloc,
        claspPoolFree,claspPoolTryFree,claspPoolMarkIpc,
        claspPoolRegMr,claspPoolDeregMr,claspPoolTryRegMr,
        claspPoolTryDeregMr,claspPoolSuspend,claspPoolResume},
  emphstyle={[1]\color{vcFunc}\bfseries},
  emph={[2]CLASP_STATEFUL,CLASP_SCRATCH,CLASP_SYMMETRIC,
        CLASP_MR_TWO_SIDED,CLASP_MR_ONE_SIDED,
        CLASP_MR_DYNAMIC,CLASP_MR_INVARIANT,
        CLASP_NOT_MANAGED,SYM_VA_HINT},
  emphstyle={[2]\color{vcFlag}\bfseries},
  columns=fixed,
  basewidth=0.5em,
  keepspaces=true,
  showstringspaces=false,
  upquote=true,
  aboveskip=0pt,
  belowskip=0pt
}

\lstdefinestyle{claspc}{
  style=claspspec,
  columns=fullflexible,
  basicstyle=\fontsize{6.7}{8.4}\selectfont\vcfont\color{vcId},
  xleftmargin=0pt,
  numbers=left,
  numberstyle=\fontsize{5.6}{8.4}\selectfont\vcfont\color{vcNum},
  numbersep=5pt,
  commentstyle=\color{vcCmt}\itshape
}

\newtcblisting{claspcode}[1][]{
  enhanced,
  listing only,
  arc=1.5pt,
  outer arc=1.5pt,
  boxrule=0.55pt,
  colback=white,
  colframe=black!50,
  left=14pt, right=4pt, top=3.5pt, bottom=3.5pt,
  boxsep=0pt,
  listing options={style=claspc},
  #1
}

\title{Clasp: Communication-Layer Address-Stable Pooling for Colocated RL Post-Training}
\author{
{\rm Ziqian Liu\textsuperscript{1}\hspace{0.65em}Xuan Zhang\textsuperscript{2}\hspace{0.65em}Zhaoyi Li\textsuperscript{1}\hspace{0.65em}Qihang Liu\textsuperscript{2}\hspace{0.65em}Junhao Yang\textsuperscript{1}\hspace{0.65em}Jingyuan Wang\textsuperscript{2}\hspace{0.65em}Haoran Zhao\textsuperscript{2}}\\
{\rm Jinzhu Wang\textsuperscript{2}\hspace{0.65em}Hao Lu\textsuperscript{2}\hspace{0.65em}Mingzhuo Chen\textsuperscript{2}\hspace{0.65em}Xin Zhang\textsuperscript{2}\hspace{0.65em}Yinben Xia\textsuperscript{2}\hspace{0.65em}Xiang Li\textsuperscript{2}\hspace{0.65em}Quan Wen\textsuperscript{2}}\\
{\rm Zekun He\textsuperscript{2}\hspace{0.65em}Yachen Wang\textsuperscript{2}\hspace{0.65em}Xianneng Zou\textsuperscript{2}\hspace{0.65em}Yibo Huang\textsuperscript{3}\hspace{0.65em}Xin Tan\textsuperscript{3}\hspace{0.65em}Yiming Qiu\textsuperscript{1}}\\[4pt]
\textsuperscript{\rm 1}The University of Hong Kong\qquad \textsuperscript{\rm 2}Tencent\qquad \textsuperscript{\rm 3}Independent Researcher
}

\begin{document}

\maketitle

\begin{abstract}
In colocated reinforcement learning (RL) post-training of large language models, rollout and training phases take turns using the same GPUs. Each phase can leave gigabytes of per-GPU communication buffers resident while idle, limiting end-to-end RL throughput. We present \sys{}, 
a communication memory virtualization framework for high-coverage, low-overhead communication buffer offloading that stays transparent to existing RL frameworks.
\sys{} releases idle buffers' physical memory during phase transitions while preserving the addresses and remote access keys needed to resume communication. It further reduces offload and restore times by managing buffers in bulk. Across diverse workloads and settings, \sys{} reclaims over 95\% of idle communication buffers and delivers up to \(2.49\times\) the end-to-end RL throughput of representative baselines.

\end{abstract}

\section{Introduction}
\label{sec:intro}

Reinforcement learning (RL) has become a key paradigm for post-training large language models (LLMs)~\cite{instructgpt,deepseekr1,li2026rlreview}.
\emph{Colocated execution}, in which rollout and training phases take turns using the same GPUs, is widely supported by RL frameworks~\cite{hybridflow,slime} and has been adopted in large-scale industrial settings~\cite{mimov26,kimik3,deepseekv41}.
While colocation allows each phase to utilize the entire GPU pool, its efficiency depends on how much GPU high-bandwidth memory (HBM) the active phase can safely reuse: HBM retained by the inactive phase can limit concurrency during rollout and increase recomputation during training. This has motivated RL frameworks to adopt \textit{memory offloading}, which temporarily moves inactive state to host memory to free HBM for the active phase.

Model weights, optimizer states, and KV caches are natural targets for memory offloading. Indeed, existing RL frameworks~\cite{hybridflow,pivotrl,rlinf,nemoaligner} already exploit these opportunities by offloading inactive weights and optimizer states to host memory and freeing KV-cache entries once their sequences finish. 
A less obvious target is the \emph{communication memory} allocated by collective and expert-parallel communication libraries (e.g., NCCL~\cite{nccl} and DeepEP~\cite{deepep2025}). These libraries manage their buffers independently of model state and often retain them for the lifetime of a communication group, which spans many RL iterations. In practice, idle communication buffers can occupy gigabytes of HBM per GPU, leaving less memory for the active phase and limiting end-to-end RL throughput.

Existing attempts to reclaim communication memory struggle with a tradeoff between memory savings and phase-switching overhead.
GPU-side offloading mechanisms~\cite{amem,nccl} can reclaim intra-node buffers, but leave NIC-registered cross-node buffers pinned in HBM, limiting overall memory savings.
In contrast, tearing down and rebuilding communication stacks at each phase transition~\cite{slime,miles}
reclaims more memory, but incurs the overhead of
reinitializing connections, re-registering buffers, and potentially recapturing CUDA Graphs.
What we need is a practical communication memory offloading solution that simultaneously achieves \emph{high coverage} to maximize memory savings, \emph{low overhead} to translate the savings into end-to-end speedups, as well as \emph{transparency} to integrate with existing RL frameworks without requiring changes to the OS kernel or device drivers.

Meeting these requirements is challenging because communication buffers have resource dependencies that extend beyond GPU-local memory management.
First, RDMA memory registrations pin physical GPU pages, preventing GPU-side virtual memory mechanisms alone from reclaiming them.
Second, high-performance MoE communication libraries such as DeepEP~\cite{deepep2025} employ \emph{one-sided} communication with pre-exchanged RDMA keys for direct access to remote buffers.
Memory re-registration may invalidate these keys, requiring costly cross-node coordination or communication stack reconstruction.
Third, multidimensional parallelism creates numerous fine-grained communication buffers, making their individual suspension and restoration costly due to repeated resource-management calls and per-group barriers.

Our key insight is that logical communication state must persist across phase transitions, whereas its underlying physical resources are needed only during active execution.
We exploit this observation in \sys{}, a transparent \emph{communication memory virtualization} system that decouples logical communication state from physical resources across GPUs and RDMA NICs (RNICs).
Specifically, \subsysA{} (\S\ref{sec:design}) enables high-coverage memory reclamation while preserving virtual addresses and remote access identities, avoiding communicator teardown and CUDA Graph recapture.
Building on \subsysA{}, \subsysB{} (\S\ref{sec:clasp-fast}) exploits the shared lifecycle of communication buffers to amortize switching overhead through bulk resource management.

\subsysA{} provides unified GPU and NIC memory virtualization through a virtual pool for each communication group.
Each pool manages the group's buffers by coordinating GPU virtual memory, intra-node peer mappings, and NIC registrations, binding physical resources only when the corresponding phase is active. 
Once a phase becomes inactive,
each pool releases physical GPU pages, peer mappings, and NIC pins while keeping virtual addresses reserved.
Across phase switches, 
it keeps RDMA access valid through two registration modes.
In two-sided communication, \subsysA{} wraps NIC registrations behind persistent virtual handles, refreshing keys upon resume while keeping pointers cached by upper layers valid.
In one-sided communication, by contrast, it uses RNIC indirect memory keys to block incoming remote accesses during suspension and locally redirect the unchanged keys to newly mapped GPU pages on resume.

Atop this virtualization layer, \subsysB{} accelerates large-scale phase switches across fine-grained buffers and parallel groups.
It reserves contiguous virtual address ranges upfront and coalesces adjacent buffers upon resume into coarse-grained physical \emph{SuperSlabs}, consolidating GPU allocation, virtual memory remapping, and intra-node peer-mapping updates into bulk steps.
RDMA buffers within a SuperSlab also share an \emph{umbrella} NIC registration so individual buffers avoid repeated registration calls.
Finally, \subsysB{} overlaps asynchronous GPU memory operations with CPU-side NIC control operations in both directions, while fusing device synchronization and per-group barriers across pools.

We implement \sys{} in Linux user space and integrate it with NCCL, DeepEP, and slime.
On a $32$-GPU NVIDIA H20 cluster across four MoE models up to $235$B parameters, \sys{} reclaims over $95\%$ of HBM used for communication, reduces phase switching latency by up to $21.8\times$ over existing offloading approaches, and incurs negligible steady-state communication overhead. Taken together, \sys{} improves end-to-end colocated RL throughput  by $1.18\times$--$2.49\times$ over representative baselines.
In summary, this paper makes
the following contributions:
\vspace{-1mm}
\setlist[itemize]{leftmargin=*}
\begin{packeditemize}
	\item We investigate the communication memory offloading dilemma in colocated RL and identify its root causes. 
    \vspace{-0.3mm}
    \item We design \sys{}, a communication memory virtualization system that enables high-coverage, low-overhead, and transparent communication memory offloading.%combining GPU and NIC virtualization (\subsysA{}) to eliminate communicator and CUDA Graph rebuilds across two-sided and one-sided stacks, with SuperSlab coalescing and overlapped GPU and CPU (\subsysB{}) to mitigate switching overhead.
    \vspace{-0.3mm}
	\item We implement and evaluate \sys{} across microbenchmarks and end-to-end MoE RL workloads, and demonstrate substantial speedup.
\end{packeditemize}

\section{Background and Motivation}\label{sec:backgroundandmotiv}

\subsection{Memory Management in Colocated RL}
\label{sec:background}

\noindent\textbf{RL deployment.} RL post-training of LLMs consists of two phases: \emph{rollout} generates trajectories and \emph{training} updates the policy using these trajectories~\cite{deepseekmath,schulman2017ppo,instructgpt}.
Disaggregated deployment assigns separate GPU pools to rollout and training, enabling independent scaling and concurrent execution~\cite{areal,laminar}.
However, balancing the two phases is challenging, and asynchronous execution complicates policy staleness control.
Colocated deployment instead time-shares the same GPUs between the two phases, avoiding static resource partitioning and weight transfers between separate GPU pools.
Recent industrial RL systems combine colocation with partial rollouts to mitigate tail latency while retaining the benefits of GPU sharing~\cite{mimov26,kimik3,deepseekv41}.

\begin{figure}[t]
	\centering
	\includegraphics[width=\linewidth]{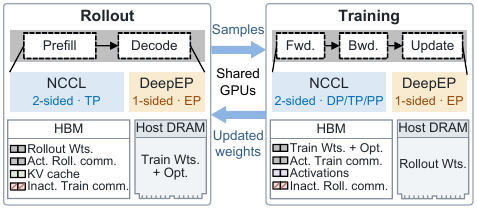}
	\caption{Colocated RL phases and communication stacks.}
	\label{fig:bg_workflow}
\end{figure}

\noindent\textbf{GPU memory reuse.}
Both rollout and training are sensitive to the available HBM capacity.
Additional HBM allows rollout to accommodate a larger KV cache and serve more concurrent sequences.
It also allows training to use larger microbatches or reduce activation recomputation.
To maximize memory reuse across phases, existing RL frameworks~\cite{hybridflow,pivotrl,rlinf,nemoaligner} release or offload inactive memory, including model weights, optimizer states, and KV caches.

\noindent\textbf{Communication memory.}
Rollout and training typically employ different parallelism strategies and maintain separate communication stacks (Figure~\ref{fig:bg_workflow}).
NCCL~\cite{demystifyingnccl} provides general-purpose collective and point-to-point communication.
Specialized libraries such as DeepEP~\cite{deepep2025} optimize token dispatch and combine for expert parallelism (EP).
These libraries allocate GPU memory for data transport and persistent communication state.

Communication buffers can be accessed by peer GPUs and RDMA NICs.
CUDA Virtual Memory Management (VMM) separates GPU virtual addresses from physical memory allocations.
RDMA introduces additional memory mappings and access permissions through memory registration.
\emph{Two-sided} communication requires matching send and receive operations.
\emph{One-sided} communication instead allows direct access to remote memory without matching receives.
High-performance MoE libraries such as DeepEP use one-sided RDMA with pre-exchanged remote access keys.
These cross-device dependencies complicate memory reclamation at phase transitions.
As a result, inactive communication buffers often remain resident in HBM, limiting the memory available to the active phase.

\subsection{The Offloading Dilemma}
\label{sec:observation}

Existing systems mostly handle inactive communication memory in three ways, as shown in Table~\ref{tab:dilemma}.
\emph{No-Offload} leaves all communication memory resident in HBM across switches.
\emph{Upstream NCCL}~\cite{nccl} uses built-in \texttt{Suspend}/\texttt{Resume} APIs over CUDA VMM to release intra-node two-sided buffers while keeping communicators and CUDA Graphs intact, leaving cross-node RDMA buffers and one-sided heaps pinned.
\emph{Full Teardown} tears down inactive communicators and symmetric heaps to free all communication memory, then rebuilds connections, re-registers buffers, and re-captures CUDA Graphs when switching back.

\begin{table}[t]
	\centering
	\footnotesize
	\setlength{\tabcolsep}{2.5pt}
	\begin{tabular}{@{}lccccccc@{}}
		\toprule
		& \multicolumn{2}{c}{\textbf{Two-Sided}}
		& \multicolumn{2}{c}{\textbf{One-Sided}}
		& \multirow{2}{*}[-1.8pt]{\begin{tabular}[c]{@{}c@{}}\textbf{Keep}\\\textbf{Graph}\end{tabular}}
		& \multirow{2}{*}[-1.8pt]{\begin{tabular}[c]{@{}c@{}}\textbf{Exec.}\\\textbf{Gain}\end{tabular}}
		& \multirow{2}{*}[-1.8pt]{\begin{tabular}[c]{@{}c@{}}\textbf{Switch}\\\textbf{Cost}\end{tabular}} \\
		\cmidrule(lr){2-3} \cmidrule(lr){4-5}
		\textbf{Approach} & \textbf{P2P} & \textbf{RDMA} & \textbf{P2P} & \textbf{RDMA} & & & \\
		\midrule
		No-Offload       & \xmark  & \xmark  & \xmark  & \xmark  & \cmark  & None & Zero   \\
		Upstream NCCL    & \cmark  & \xmark  & \xmark  & \xmark  & \cmark  & Low  & Mid \\
		Full Teardown & \cmark  & \cmark  & \cmark  & \cmark  & \xmark  & High & High   \\
		\midrule
		\textbf{Clasp}   & \cmarkb & \cmarkb & \cmarkb & \cmarkb & \cmarkb & \textbf{High} & \textbf{Low} \\
		\bottomrule
	\end{tabular}
	\caption{Tradeoffs across communication offloading approaches (\textbf{P2P}: intra-node local and NVLink buffers; \textbf{RDMA}: cross-node GPUDirect RDMA buffers).}
	\label{tab:dilemma}
\end{table}

\begin{figure}[t]
	\centering
	\includegraphics[width=\linewidth]{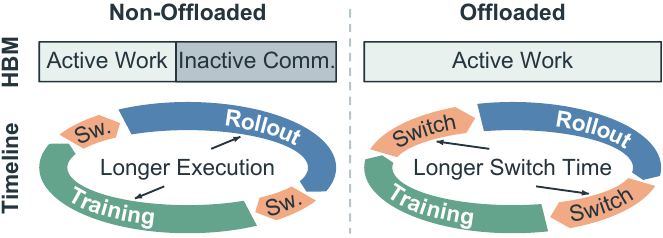}
	\caption{Execution gain versus switching cost across a colocated RL iteration.}
	\label{fig:abstract_timeline}
\end{figure}

None of the existing strategies resolves the trade-off between execution speedup and switching overhead to shorten end-to-end iteration time.
As shown in Figure~\ref{fig:abstract_timeline}, reclaiming inactive communication HBM provides additional memory headroom to accelerate the active phase (e.g., via higher rollout concurrency, larger microbatches, or less recomputation), yet suspending and resuming resources at each transition adds switching delay.
Offloading therefore shortens an iteration only when \emph{execution time saved} exceeds \emph{switch time added}. However, partial offloading saves too little execution time, whereas full teardown adds excessive switching delay.

\noindent\textbf{Requirements.}
Overcoming this dilemma in production RL clusters imposes three requirements:
\emph{(R1)~High coverage.} Reclaim nearly all inactive communication HBM across both two-sided collective buffers and one-sided symmetric heaps to unlock substantial execution-time savings in both phases.
\emph{(R2)~Low overhead.} Keep suspend and resume latency well below the execution time saved so memory savings translate into end-to-end speedups.
\emph{(R3)~Transparency.} Integrate with existing RL frameworks in user space without modifying the OS kernel or GPU/RDMA drivers.

\subsection{Root Causes and Challenges}
\label{sec:challenges}

Meeting the three requirements is difficult because communication stacks couple GPU memory to persistent kernel and NIC states while fragmenting it across fine-grained parallel channels, posing three fundamental challenges.

\begin{figure}[t]
	\centering
	\includegraphics[width=\linewidth]{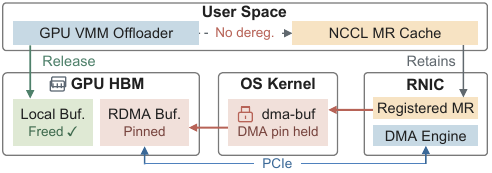}
	\caption{Cross-node HBM pinning by retained NIC MRs.}
	\label{fig:c1_pinning}
\end{figure}

\noindent\textbf{Challenge C1: Coupled NIC registrations and HBM residency.}
To ensure safe direct network access, the OS kernel keeps GPU pages resident while NIC registrations remain active, yet communication libraries retain those registrations for the communicator's entire lifetime.
As shown in Figure~\ref{fig:c1_pinning}, cross-node buffers are exported as \texttt{dma-bufs} and registered with the RNIC as memory regions (MRs), keeping physical pages pinned in HBM while those registrations remain active.
Because upper-layer channels and MR caches hold these MR handles across phases, VMM-based offloading (\emph{e.g.}, NCCL 2.32) reclaims intra-node two-sided buffers while leaving cross-node HBM pinned, forcing existing RL frameworks to tear down the entire communicator to reclaim it.

\begin{figure}[t]
	\centering
	\includegraphics[width=\linewidth]{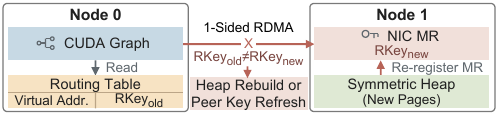}
	\caption{Remote \texttt{RKey} mismatch upon heap reallocation.}
	\label{fig:c2_rkey}
\end{figure}

\noindent\textbf{Challenge C2: Coupled remote keys and physical pages.}
Unlike two-sided communication whose host transport threads dynamically read MR keys per transfer, one-sided communication pre-shares remote access keys once at startup, yet standard NIC registrations tie each key to a specific set of physical pages.
As shown in Figure~\ref{fig:c2_rkey}, mapping fresh HBM pages on resume creates a new \texttt{dma-buf} MR with a new remote key (\texttt{RKey}), invalidating the \texttt{RKey}s cached in remote peers' device state.
Because one-sided libraries treat these pre-shared keys as immutable for the heap's lifetime, physical pages cannot be transparently reallocated without intrusive library modifications for cross-node key refresh and fencing; existing systems therefore either leave symmetric heaps pinned in HBM or destroy and recreate the entire heap at each switch, which mutates heap virtual addresses and forces costly CUDA Graph recapture.

\begin{figure}[t]
	\centering
	\includegraphics[width=\linewidth]{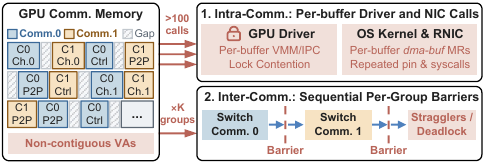}
	\caption{Switching overhead from per-buffer calls and per-group barriers.}
	\label{fig:c3_fragmentation}
\end{figure}

\noindent\textbf{Challenge C3: Fine-grained buffer fragmentation.}
Even when virtual addresses and remote keys are preserved, phase switches transition an entire stage's communication stack at once, whereas communication libraries allocate and manage buffers individually.
As shown in Figure~\ref{fig:c3_fragmentation}, a GPU under multi-dimensional parallelism hosts multiple communicators, each scattering dozens of channel and control buffers across non-contiguous virtual addresses that cannot be remapped or registered in bulk.
Within each communicator, handling buffers one by one multiplies VMM and cross-GPU IPC remapping calls that contend in the GPU driver across local GPUs, alongside repeated kernel \texttt{dma-buf} MR syscalls on the RNIC.
Across communicators, switching groups one after another repeats device synchronizations and per-communicator barriers, severely inflating switch latency or deadlocking under inconsistent subgroup orders.

\section{Clasp Overview}
\label{sec:overview}

\begin{figure}[t]
	\centering
	\includegraphics[width=\linewidth]{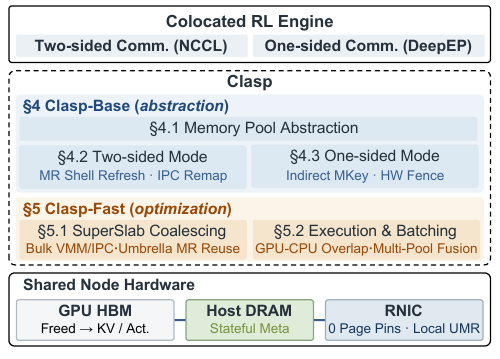}
    \vspace{-6mm}
	\caption{\sys{} architecture.}
	\label{fig:clasp_overview}
\end{figure}

In colocated RL, logical communication state persists across phase transitions, but physical resources are needed only during active execution.
\sys{} decouples their lifetimes through a user-space virtualization layer between communication libraries and device drivers (Figure~\ref{fig:clasp_overview}).
Its core abstraction is a virtual memory pool for each communication group.
Each pool jointly manages GPU memory, peer mappings, and NIC registrations.

\noindent\textbf{Execution workflow.}
Communication libraries use thin adapters to allocate and register buffers through these pools.
Active communication follows the original data path.
At each phase transition, the RL engine drains ongoing communication before suspending the outgoing pools and resuming the incoming pools.

\noindent\textbf{System components.}
\subsysA{} (\S\ref{sec:design}) implements the pool abstraction across GPUs and NICs.
For two-sided communication, it preserves registration handles and refreshes their keys on resume.
For one-sided communication, it preserves remote access keys through RNIC hardware indirection.
Both modes retain existing communicators and captured CUDA Graphs.
Building on \subsysA{}, \subsysB{} (\S\ref{sec:clasp-fast}) exploits a common property of communication buffers: they are allocated individually but suspended and resumed together.
It coalesces adjacent buffers into \emph{SuperSlabs} to consolidate GPU memory mappings and NIC registrations.
It further reduces switching costs through GPU--CPU overlap and batched synchronization.

\section{Clasp-Base}
\label{sec:design}

\subsection{Memory Pool Abstraction}
\label{sec:abstraction}

To decouple persistent communication state from phase-scoped GPU and NIC resources, \subsysA{} abstracts each communication group into an isolated virtual memory pool, \pool.
The pool exposes stable virtual addresses and RDMA descriptors to upper-layer libraries, while managing physical GPU pages, peer mappings, and NIC pins collectively across phase switches.

\begin{table}[t]
  \par\hrule height 0.8pt\kern 2.5pt
  \vcsechdr{// GPU Memory Plane}
\begin{lstlisting}[style=claspspec]
claspPoolAlloc()            // allocate persistent VA in pool
  CLASP_SCRATCH             //   zero-copy discard & zero-fill
  CLASP_STATEFUL            //   host backup or GPU-resident
  CLASP_SYMMETRIC           //   uniform cross-rank VA base
claspPoolMarkIpc()          // track NVLink P2P shared buffer
claspPoolFree()             // free managed buffer from pool
\end{lstlisting}
  \par\kern 2pt\hrule height 0.4pt\kern 2.5pt
  \vcsechdr{// RDMA NIC Plane}
\begin{lstlisting}[style=claspspec]
claspPoolRegMr()            // register virtual MR on NIC
  CLASP_MR_TWO_SIDED        //   in-place key refresh on resume
  CLASP_MR_ONE_SIDED        //   unchanged remote rkey
claspPoolDeregMr()          // deregister virtual MR
\end{lstlisting}
  \par\kern 2pt\hrule height 0.4pt\kern 2.5pt
  \vcsechdr{// Lifecycle Management}
\begin{lstlisting}[style=claspspec]
claspPoolCreate()           // create isolated virtual pool
claspPoolDestroy()          // release pool & VA reservations
claspPoolSuspend()          // unbind HBM, IPC & NIC pins
claspPoolResume()           // rebind fresh HBM, IPC & NIC MRs
\end{lstlisting}
  \par\kern 2pt\hrule height 0.8pt
  \vspace{2mm}
  \caption{Core interface of \pool.}
  \label{tab:clasp_api}
  \vspace{-4pt}
\end{table}

\noindent\textbf{GPU memory plane.}
\pool decouples virtual addresses from physical HBM via CUDA VMM, mapping physical pages only while active so pointers stay fixed and pre-captured CUDA Graphs remain valid without recapture.
As illustrated in Table~\ref{tab:clasp_api},
\apifn{claspPoolAlloc} supports three allocation flags. \apiflag{CLASP\_SCRATCH} marks bulk transport buffers that are discarded without copies on suspend and zero-filled on resume.
\apiflag{CLASP\_STATEFUL} marks small control structures, which are backed up to host DRAM by default or kept GPU-resident per pool.
\apiflag{CLASP\_SYMMETRIC} aligns base addresses across ranks for symmetric heaps.
When buffers are shared over NVLink via CUDA IPC, \apifn{claspPoolMarkIpc} tracks their peer mappings to preserve peer addresses across switches.
Finally, \apifn{claspPoolFree} reclaims dynamically freed buffers during a pool's lifetime, tearing down their physical mappings and associated state without disturbing other active allocations.

\noindent\textbf{RDMA NIC plane.}
To unpin HBM on suspend despite fresh hardware keys on resume, \pool wraps NIC registrations behind a persistent virtual MR handle compatible with standard RDMA Verbs, decoupling upper-layer descriptors from transient kernel page pins.
Beneath this handle, \apifn{claspPoolRegMr} provides two registration modes matched to protocol semantics: \apiflag{CLASP\_MR\_TWO\_SIDED} keeps the MR handle fixed while refreshing its keys in place upon resume for two-sided communication, whereas \apiflag{CLASP\_MR\_ONE\_SIDED} preserves an unchanged remote key across physical remappings for one-sided heaps.
Conversely, \apifn{claspPoolDeregMr} retires individual virtual MRs before pool destruction, revoking remote access and releasing their underlying NIC registrations.

\noindent\textbf{Lifecycle management.}
\pool manages lifecycle transitions at two timescales.
\apifn{claspPoolCreate} and \apifn{claspPoolDestroy} maintain virtual address ranges and MR descriptors across a communicator's lifetime.
Within this lifetime, the pool alternates between \emph{active} and \emph{suspended} states across phases.
Before suspending a phase, the RL engine or communication library synchronizes ranks and drains ongoing communication so no GPU kernel or transfer accesses the pool.
\apifn{claspPoolSuspend} then backs up any offloaded stateful data and releases NIC registrations, intra-node peer mappings, and physical HBM.
\apifn{claspPoolResume} rebinds fresh resources beneath the preserved virtual addresses and MR handles.

\begin{codelisting}[t]
\begin{claspcode}
// (a) Two-sided adapter (NCCL): init & IB registration
claspPoolCreate(&comm_cfg, &comm->pool);
claspPoolAlloc(comm->pool, csz, CLASP_STATEFUL, &devComm);
claspPoolAlloc(comm->pool, bsz, CLASP_SCRATCH, &chanBuf);
if (is_nvlink_p2p)
  claspPoolMarkIpc(comm->pool, chanBuf);
claspPoolRegMr(comm->pool, pd, chanBuf, bsz, acc,
               CLASP_MR_TWO_SIDED, &chanMr);

// (b) One-sided adapter (DeepEP): symBase & fixed rkey
claspPoolCreate(&ep_cfg, &ep->pool);
claspPoolAlloc(ep->pool, msz, CLASP_STATEFUL, &routeMeta);
claspPoolAlloc(ep->pool, hsz,
               CLASP_SCRATCH | CLASP_SYMMETRIC, &symBase);
claspPoolRegMr(ep->pool, pd, symBase, hsz, acc,
               CLASP_MR_ONE_SIDED, &epMr);
exchange_rkey_once(epMr->rkey);        // cached in peer tables

// (c) RL phase switch (slime): quiesce & switch
quiesce_streams_and_barrier(world_comm);
for (int i = 0; i < n_pools; i++)
  claspPoolSuspend(stage_pools[i]);    // or claspPoolResume
\end{claspcode}
\vspace{-4pt}
\caption{Adapter integration for two-sided NCCL, one-sided DeepEP, and RL phase switches atop \pool.}
\label{lst:integration}
\vspace{-4pt}
\end{codelisting}

\noindent\textbf{An adapter integration example.}
Adapting existing stacks to \pool modifies only initialization and phase-switch paths, leaving collective algorithms, GPU kernels, and transport protocols untouched.
As shown in Listing~\ref{lst:integration}, in two-sided NCCL (lines~1--8), communicator setup creates \code{comm->pool}, allocates device communicator state (\code{devComm}) alongside channel buffers (\code{chanBuf}, marking intra-node NVLink channels via \apifn{claspPoolMarkIpc}), and registers cross-node channel buffers under \apiflag{CLASP\_MR\_TWO\_SIDED}.
In one-sided DeepEP, initialization creates \code{ep->pool}, places persistent routing tables (\code{routeMeta}) alongside a cross-rank aligned symmetric heap (\code{symBase}, via \apiflag{CLASP\_SCRATCH}\,|\,\apiflag{CLASP\_SYMMETRIC}), registers \code{symBase} under \apiflag{CLASP\_MR\_ONE\_SIDED}, and broadcasts \code{epMr->rkey} once at startup.
Finally, because both stacks expose uniform \pool handles, the RL engine needs no library-specific offload logic: at each phase boundary, it synchronizes ongoing work once and iterates uniformly over \code{stage\_pools} to suspend the outgoing phase or resume the incoming one.

\subsection{Two-Sided Mode}
\label{sec:bilateral}

\begin{figure}[t!]
  \centering
  \includegraphics[width=0.96\linewidth]{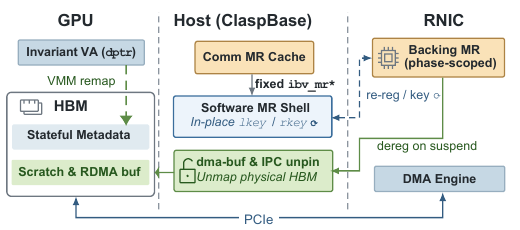}
  \vspace{-2pt}
  \caption{System design of \subsysA's two-sided mode.}
  \label{fig:bilateral_design}
\end{figure}

In two-sided communication such as NCCL's point-to-point Send/Recv and collectives, GPU kernels access channel buffers solely through virtual pointers, while host transport threads read MR keys dynamically from cached \code{ibv\_mr*} handles per transfer.
Consequently, only virtual addresses and upper-layer MR pointers must persist across phases, whereas physical HBM pages, intra-node NVLink mappings, and RNIC \code{dma-buf} registrations only need to exist while a phase is active.
Figure~\ref{fig:bilateral_design} shows how \pool realizes \apiflag{CLASP\_MR\_TWO\_SIDED} purely in software without specialized RNIC hardware: on the GPU side, the pool keeps local and intra-node peer virtual addresses reserved across VMM remappings; on the host and RNIC side, it places a persistent MR shell in front of a replaceable \code{dma-buf} registration.

\begin{algorithm}[t!]
\caption{Key Operations in Two-Sided Mode}
\label{alg:bilateral}
\footnotesize
\algrenewcommand\textproc[1]{\textnormal{#1}}
\begin{algorithmic}[1]
\Function{RegTwoSidedMr}{$P$, pd, va, sz}\algcmt{cached by caller}
  \State $m$.backing $\gets$ RegMr(pd, va, sz)\algcmt{pin HBM via dma-buf}
  \State $m$.pub.\{lkey, rkey\} $\gets m$.backing.\{lkey, rkey\}\algcmt{init shell}
  \State \Return \&$m$.pub\algcmt{fixed ibv\_mr* shell pointer}
\EndFunction
\Function{SuspendTwoSided}{$P$}\algcmt{streams \& threads quiesced}
  \State DeregMr($m$.backing);\ $m$.pub.\{lkey, rkey\} $\gets 0$\algcmt{clear keys}
  \State UnbindIpc($P$);\ UnbindHbm($P$)\algcmt{release IPC \& HBM}
\EndFunction
\Function{ResumeTwoSided}{$P$}\algcmt{refresh shell in place}
  \State RebindHbm($P$);\ RebindIpc($P$)\algcmt{remap HBM \& IPC}
  \State $m$.backing $\gets$ RegMr($m$.pd, $m$.va, $m$.sz)\algcmt{new backing MR}
  \State $m$.pub.\{lkey, rkey\} $\gets m$.backing.\{lkey, rkey\}\algcmt{refresh keys}
\EndFunction
\end{algorithmic}
\end{algorithm}

\noindent\textbf{Register MR.}
Communication libraries cache returned \code{ibv\_mr*} pointers in private tables and dereference their key fields directly on the data path, making it intrusive to flush caches or change handle types.
\pool avoids both by wrapping each registered buffer in a persistent software shell that embeds a standard \code{ibv\_mr} header (\code{m.pub}) at offset zero alongside a replaceable backing registration (\code{m.backing}).
As shown in Algorithm~\ref{alg:bilateral}, at registration time, \pool registers the currently mapped HBM pages on the RNIC, copies the initial keys into the public header, and returns the shell's address as a standard \code{ibv\_mr*} pointer; upper layers thus cache a stable, binary-compatible handle while \pool retains control over the underlying NIC pin.

\noindent\textbf{Suspend.}
To reclaim HBM safely, suspend tears down external cross-device references before releasing local pages. Specifically, cross-node pages are pinned by RNIC \code{dma-buf} MRs, while intra-node NVLink buffers are imported by peer GPUs into their own virtual address spaces via IPC handles.
Once ongoing communication finishes, \pool tears down these external references first: it deregisters each shell's backing MR, zeroes the keys in the public header to invalidate stale credentials while keeping cached pointers valid, and detaches imported peer mappings and exported IPC handles (\code{UnbindIpc}).
With all external pins cleared, \pool backs up small stateful structures (e.g., device communicator state and ring counters, when host backup is enabled) and then unmaps and releases local physical HBM (\code{UnbindHbm}), discarding bulk scratch channel buffers while keeping local and peer virtual ranges reserved.

\noindent\textbf{Resume.}
Because both IPC handles and RNIC \code{dma-buf} MRs bind to specific physical pages, resume reconstructs resources from the bottom up.
\pool first maps fresh physical HBM onto the reserved local virtual addresses, restoring stateful structures to preserve channel sequence numbers and zero-filling scratch buffers.
For intra-node channels, ranks then export and exchange the new physical VMM handles and remap them onto the same reserved peer virtual addresses (\code{RebindIpc}), keeping peer-side CUDA Graphs valid.
Finally, \pool registers a new backing MR over the remapped pages and overwrites the fresh \code{lkey} and \code{rkey} in place inside the public shell; because upper layers still reference the same shell and transport threads read keys dynamically per transfer, subsequent transfers automatically pick up the new keys without cross-node key synchronization.

\subsection{One-Sided Mode}
\label{sec:onesided}

\begin{figure}[t!]
  \centering
  \includegraphics[width=\columnwidth]{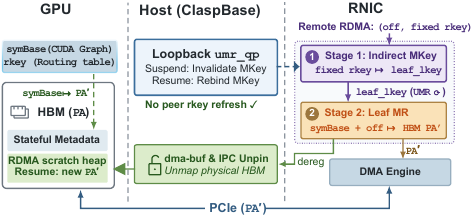}
  \caption{System design of \subsysA's one-sided mode.}
  \label{fig:onesided_design}
\end{figure}

In two-sided mode (\S\ref{sec:bilateral}), host transport threads read keys from cached MR handles per transfer. In one-sided communication, GPUs instead access remote symmetric heaps directly, capturing the symmetric virtual base (\texttt{symBase}) into CUDA Graphs and caching remote \texttt{rkey}s in device transport state at startup. Updating a host MR shell leaves these GPU-cached keys stale, while changing \texttt{rkey}s on resume would require peers to intrusively refresh their device state before accessing the heap. \subsysA{} instead preserves both \texttt{symBase} and peer-visible \texttt{rkey}s across physical reallocations, revoking and rebinding access locally on the target RNIC. Figure~\ref{fig:onesided_design} and Algorithm~\ref{alg:onesided} show how \pool coordinates both planes.
On the GPU side (\apiflag{CLASP\_SYMMETRIC}), \pool reserves an identical \code{symBase} across ranks via fixed-address CUDA VMM reservation at startup and keeps it reserved across phases, preserving remote base-plus-offset addressing and local CUDA Graphs (with any intra-node IPC buffers handled as in \S\ref{sec:bilateral}).
Inside the RNIC (\apiflag{CLASP\_MR\_ONE\_SIDED}), \pool resolves incoming remote requests through \emph{two-stage hardware translation}: a persistent Stage~1 \emph{Indirect MKey} maps the unchanged \code{rkey} to a replaceable Stage~2 \code{dma-buf} \emph{leaf MR}, which translates the target offset into the currently mapped physical HBM pages.

\begin{algorithm}[t!]
\caption{Key Operations in One-Sided Mode}
\label{alg:onesided}
\footnotesize
\algrenewcommand\textproc[1]{\textnormal{#1}}
\begin{algorithmic}[1]
\Function{RegOneSidedMr}{$P$, pd, symBase, sz}\algcmt{once at init}
  \State $m$.leaf $\gets$ RegMr(pd, symBase, sz)\algcmt{pin HBM via dma-buf}
  \State $m$.imkey $\gets$ CreateIndirectMkey(pd)\algcmt{persistent MKey}
  \State UmrBind($P$.umr\_qp, $m$.imkey, $m$.leaf)\algcmt{bind via UMR}
  \State \Return $m$\algcmt{broadcast fixed $m$.imkey.rkey once}
\EndFunction
\Function{SuspendOneSided}{$P$}\algcmt{streams \& barrier quiesced}
  \State LocalInv($P$.umr\_qp, $m$.imkey)\algcmt{HW fence before unpin}
  \State DeregMr($m$.leaf);\ UnbindHbm($P$)\algcmt{release MR \& HBM}
\EndFunction
\Function{ResumeOneSided}{$P$}\algcmt{local only, no key exchange}
  \State RebindHbm($P$)\algcmt{map fresh HBM onto symBase}
  \State $m$.leaf $\gets$ RegMr($m$.pd, $m$.symBase, $m$.sz)\algcmt{new leaf MR}
  \State UmrBind($P$.umr\_qp, $m$.imkey, $m$.leaf)\algcmt{repoint locally}
\EndFunction
\end{algorithmic}
\end{algorithm}

\noindent\textbf{Register MR.}
Since standard \code{dma-buf} registrations mint a new key whenever physical pages change, exposing a physical MR directly would invalidate peers' cached keys on resume.
As illustrated in Algorithm~\ref{alg:onesided}, \pool decouples the peer-visible credential from physical page pins using Indirect MKeys and User-Mode Memory Registration (UMR), standard unprivileged user-space features on commodity RNICs (e.g., NVIDIA ConnectX-5 and later) that require no OS or driver modifications.
Because the RNIC executes fast key updates as work queue requests rather than slow kernel syscalls, \pool maintains a shared per-domain loopback queue pair (\code{P.umr\_qp}) connected to itself to submit UMR operations directly to NIC hardware.
At initialization, \pool registers the mapped HBM pages as a Stage~2 leaf MR (\code{m.leaf}), binds a persistent Stage~1 Indirect MKey (\code{m.imkey}) to it via UMR, and exposes the Indirect MKey's \code{rkey} to be broadcast once for the entire job.

\noindent\textbf{Suspend.}
In two-sided mode, clearing keys in host memory suffices because transport threads re-read keys after resume; in one-sided mode, by contrast, remote GPUs retain the fixed \code{rkey} in device memory even after quiescence, so any erroneous remote write while suspended could silently corrupt HBM after it is reassigned (e.g., to rollout KV caches).
\pool prevents this locally via a \emph{fence-before-unpin} order: it first posts a local invalidation work request on the loopback QP to disable the Stage~1 Indirect MKey in RNIC hardware while keeping the key slot allocated, providing fail-stop PCIe DMA isolation that rejects unexpected writes (and faults the offending RC QP).
Only after hardware invalidation completes does \pool deregister the Stage~2 leaf MR to release kernel \code{dma-buf} pins, back up any offloaded stateful metadata (e.g., device routing tables and signal counters), and then unmap and release local HBM, discarding the scratch heap while keeping \code{symBase} reserved.

\noindent\textbf{Resume.}
Since remote peers already hold the unchanged \code{rkey} and \code{symBase}, each rank executes resume independently on its local GPU and RNIC without cross-node key synchronization.
\pool first maps fresh physical HBM onto \code{symBase}, restoring any offloaded stateful metadata and zero-filling the scratch heap so recycled HBM contents cannot trigger false arrival flags in GPU polling kernels.
Next, it registers a new Stage~2 leaf MR over the remapped pages and posts a UMR work request on the loopback QP to atomically repoint the Stage~1 Indirect MKey and re-enable access.
Because UMR updates only the Stage~1 indirection entry in NIC hardware regardless of heap size, rebinding completes locally in user space, and incoming remote RDMA requests transparently land on the new physical pages while pre-captured CUDA Graphs replay unchanged.

\section{Clasp-Fast}
\label{sec:clasp-fast}

With \subsysA{} (\S\ref{sec:design}) establishing the communication memory virtualization for safe, high-coverage reclamation, we now address the system bottlenecks that arise during large-scale suspend and resume: fragmented
memory allocation and mapping, frequent NIC control-plane operations, and
unoptimized execution scheduling. \subsysB{} tackles these overheads by combining SuperSlab-based coalescing (\S\ref{sec:fast-coalescing}), which consolidates physical allocations, mappings, NIC registrations, and host transfers over contiguous virtual regions, with execution scheduling and batching (\S\ref{sec:fast-sched}), which pairs GPU--CPU overlap with intra- and inter-pool fusion.

\subsection{SuperSlab-Based Coalescing}
\label{sec:fast-coalescing}

Allocations within a pool arrive incrementally during initialization but are suspended and resumed together at phase switches. \subsysB{} exploits this shared lifecycle by reserving contiguous virtual address ranges upfront so consecutively placed buffers can share a single physical allocation, mapping, and NIC registration on resume, reducing VMM and NIC operations.

\begin{figure}[t]
  \centering
  \includegraphics[width=\columnwidth]{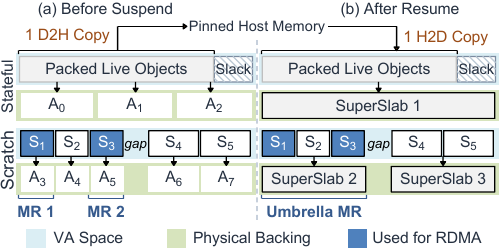}
  \caption{Contiguous placement, SuperSlab formation, and umbrella MR reuse in \subsysB{}.}
  \label{fig:superslab-formation}
\end{figure}

\noindent\textbf{Contiguous virtual regions.}
Since upper-layer pointers remain fixed after allocation, buffers placed at scattered virtual addresses cannot later share a single mapping or bulk copy. Therefore, \subsysB{} reserves a contiguous virtual address range per pool for each region type (scratch, stateful, and IPC for peer-shared buffers). Scratch buffers are placed individually, whereas small stateful and IPC allocations are packed into shared chunks to avoid per-object VMM padding (2~MiB on our platform). As allocations arrive
incrementally, these units are placed one after another in their respective
ranges, each initially backed by its own physical mapping due to dynamic
allocation.
Beyond preparing each region for physical coalescing, this contiguous layout allows \subsysB{} to back up and restore the packed live objects in the stateful region in a single transfer each way via a reusable pinned host buffer, as shown in Figure~\ref{fig:superslab-formation}(a), avoiding per-object copies and repeated host pinning.

\noindent\textbf{Resume-time coalescing.}
To reduce repeated GPU driver calls and intra-node handle exchanges during resume, \subsysB{} forms \emph{SuperSlabs} by merging adjacent virtual ranges (chunks in the stateful and IPC regions or contiguous scratch buffers) up to a maximum size (2~GiB by default) and splitting at any gap, as shown in Figure~\ref{fig:superslab-formation}(b).
Regions in one SuperSlab can then share a single physical backing, requiring
only one physical allocation and one remapping on resume, and are unmapped and
released as a unit on the next suspend. In the IPC region, each SuperSlab similarly exports a single shared handle for peers to remap upon resume.
Freeing a buffer inside an active SuperSlab removes only its metadata without
splitting the slab; its physical memory is reclaimed on the next suspend,
leaving a gap on the next resume.

\noindent\textbf{Umbrella NIC MR reuse.}
To avoid per-buffer \code{dma-buf} registrations during resume, \subsysB{} covers an entire SuperSlab with a single \emph{umbrella MR}, while standalone buffers outside any SuperSlab fall back to per-buffer registration. As shown in Figure~\ref{fig:superslab-formation}(b), RDMA buffers within the same slab, such as $S_1$ and $S_3$, share this registration.
When registering or restoring a buffer, \subsysB{}
checks whether an umbrella MR already exists for that SuperSlab with the same 
protection domain and compatible access flags (granting full read/write/atomic 
permissions while keeping modifiers such as relaxed ordering distinct). If so, \subsysB{} reuses the existing MR; otherwise, it registers the entire SuperSlab with those flags and caches the MR for reuse. For each registered buffer in the
pool, \subsysB{} either updates the \code{lkey} and \code{rkey} in its existing handle in
place or uses UMR to rebind its indirect MKey to the new backing MR while preserving the unchanged remote key.

\subsection{Execution Scheduling and Batching}
\label{sec:fast-sched}

\begin{figure}[t]
  \centering
  \includegraphics[width=\columnwidth]{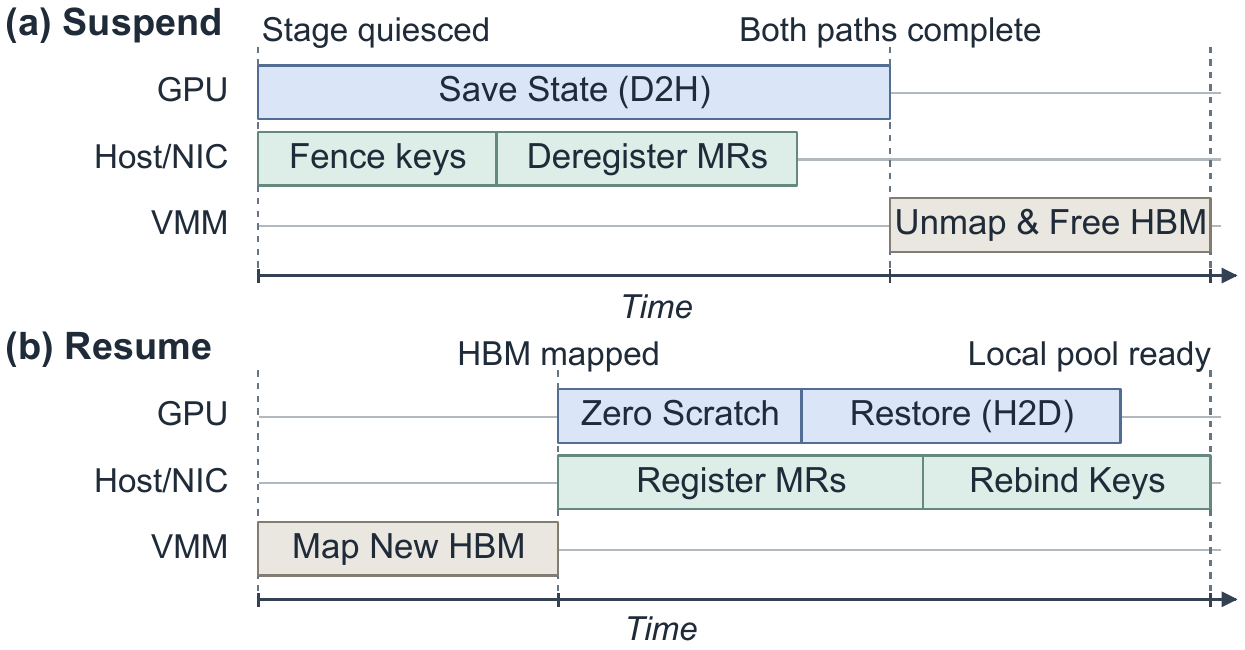}
  \vspace{-4mm}
  \caption{Overlapped GPU and host/NIC operations during suspend and resume.}
  \label{fig:gpu-nic-overlap}
\end{figure}

\noindent\textbf{Overlapping GPU and host/NIC operations.}
With the coalescing mechanisms above reducing VMM and MR calls to bulk
operations, suspend/resume latency spans two independent execution paths: GPU memory operations and host-side NIC control paths. \subsysB{} overlaps both paths in either direction using a per-device non-blocking CUDA stream as shown in Figure~\ref{fig:gpu-nic-overlap}. On suspend, after quiescing active GPU work, \subsysB{} enqueues the asynchronous device-to-host copy of offloaded stateful data onto this stream and immediately executes CPU-side NIC fencing and MR deregistration in parallel, synchronizing the stream before VMM unmapping. On resume, right after VMM remapping, \subsysB{} enqueues asynchronous scratch zero-filling and any offloaded stateful host-to-device restoration onto the stream, concurrently performs CPU-side umbrella MR registration and key/UMR rebinding, and synchronizes the stream only after NIC rebinding.

\noindent\textbf{Within-pool batching and compaction.}
For GPU memory regions in the same pool that are exposed to peer ranks
(e.g., NCCL symmetric windows), \subsysB{} batches the pending mappings by
communication group so the adapter can exchange their descriptors in one
intra-node AllGather per group, with a single final resume barrier once
remapping is complete, avoiding a separate exchange and barrier for each region.
For a GPU memory region shared by several RDMA connections, each with its own
registration, \subsysB{} exports a single DMA-BUF file descriptor on resume
and uses it to restore the registrations in parallel, registering each leaf MR
before rebinding the corresponding indirect MKey.
For IPC buffers with a stateful header and a scratch payload, \subsysB{}
packs only the headers into a per-pool host buffer on suspend and copies
them back to their original GPU addresses on resume.

\noindent\textbf{Multi-pool operation fusion.}
When a rank maintains multiple communication pools (e.g., separate parallelism
groups), suspending or resuming them individually repeats device
synchronization, transport quiescence, and communicator barriers. \subsysB{}'s
batched interfaces fuse these steps across pools into a single device
synchronization and quiescence check, one pre-suspend barrier, and one
post-resume barrier. If a global group is supplied, all subgroups collapse into one barrier. Otherwise, because sequential subgroup barriers risk cyclic deadlocks under conflicting per-rank orders, \subsysB{} deduplicates equivalent groups and runs orthogonal subgroup barriers concurrently across host threads.

\section{Implementation}
\label{sec:impl}

We implement \sys{} in Linux user space without modifying the OS kernel, GPU drivers, RNIC firmware, or communication CUDA kernels.
The core runtime comprises ${\sim}3.6$K lines of C/C++ for \pool{} atop CUDA VMM and RDMA Verbs, together with ${\sim}2.4$K lines for an \code{LD\_PRELOAD} interposer.
Adapting NVIDIA NCCL~\cite{nccl} requires only $295$ lines of C/C++ ($180$ for two-sided collectives and intra-node P2P/NVLS, and $115$ for one-sided symmetric windows supporting DeepEP V2).
PyTorch, DeepEP~\cite{deepep2025}, NVSHMEM~\cite{ma2026demystifyingnvshmem}, slime~\cite{slime}, Megatron-LM, and SGLang~\cite{sglang} require no source-code changes or recompilation: at runtime, Python import hooks wrap framework phase switches and DeepEP buffer constructors (deriving pool tags from exposed buffer descriptors), while the interposer redirects underlying CUDA, Verbs, and communicator calls into \sys{}.

To simplify adaptation to upper-layer communication libraries, \sys{} indexes reserved virtual ranges in a global table for $O(1)$ address lookup, letting low-level free and NIC registration paths (\apifn{claspPoolFree} and \apifn{claspPoolRegMr}) resolve owning pools from raw pointers without modifying intermediate function signatures.
For VMM coalescing (\S\ref{sec:fast-coalescing}), because imported IPC handles must be mapped from offset zero, \sys{} merges IPC buffers into one SuperSlab only when peers reserve matching mirror ranges at allocation time; buffers marked for IPC post-allocation (\apifn{claspPoolMarkIpc}) or requiring symmetric or standalone handles bypass coalescing to preserve independent handles.

\section{Evaluation}
\label{sec:eval}

We evaluate \sys{} across end-to-end colocated RL post-training (\S\ref{sec:eval-e2e}), communication offloading microbenchmarks (\S\ref{sec:eval-micro}), system overheads (\S\ref{sec:eval-overhead}), component ablations (\S\ref{sec:eval-ablation}), and scalability and hardware fencing (\S\ref{sec:eval-scale-fence}).

\noindent\textbf{Testbed and baselines.} All experiments run on a $4$-node, $32$-GPU cluster.
Each node is equipped with $8$ NVIDIA H20 GPUs ($96$~GB HBM per GPU) interconnected via intra-node NVSwitch, and paired $1{:}1$ with $8\times 200$~Gb/s ConnectX-7 RNICs over a cross-node RoCEv2 GPUDirect RDMA fabric.
Nodes run NVIDIA Driver 535, CUDA 12.9, MLNX\_OFED 5.8. \sys{} is integrated into NCCL v2.32.7~\cite{nccl}, DeepEP~\cite{deepep2025}, and slime~\cite{slime} atop SGLang~\cite{sglang}.
We compare \subsysB{} (labeled \sys{} when unambiguous) against three baselines (\S\ref{sec:observation}). \emph{No-Offload} keeps all communication memory resident in HBM. \emph{Upstream NCCL}~\cite{nccl} invokes NCCL v2.32's built-in VMM suspend/resume. \emph{Full Teardown}~\cite{slime} destroys and rebuilds inactive communication stacks and CUDA Graphs at each switch.

\subsection{End-to-End RL Training}
\label{sec:eval-e2e}

\begin{figure}[t]
  \centering
  \includegraphics[width=0.99\linewidth]{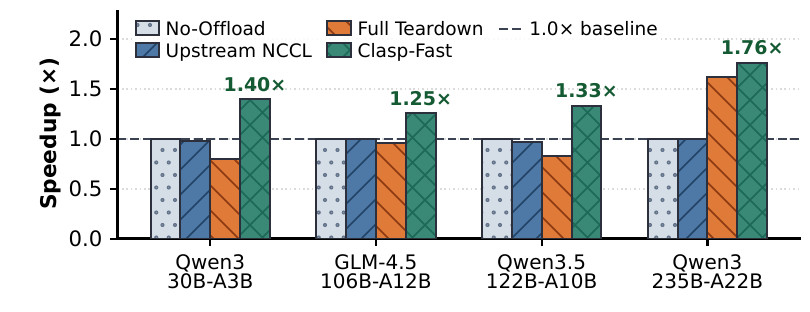}
  \vspace{-4mm}
  \caption{Normalized end-to-end RL throughput across four MoE models (\textit{No-Offload} $= 1.0\times$).}
  \vspace{-2mm}
  \label{fig:e2e_4models}
\end{figure}

\begin{figure}[t]
  \centering
  \includegraphics[width=0.99\linewidth]{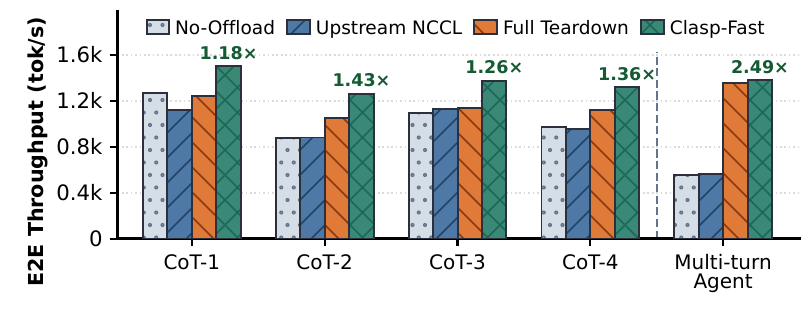}
  \vspace{-4mm}
  \caption{End-to-end RL throughput of Qwen3.5-122B across four single-turn CoT and a multi-turn agent workload.}
  \label{fig:e2e_qwen122b_settings}
\end{figure}

\noindent\textbf{Setup and metric.}
All end-to-end workloads run colocated BF16 GRPO~\cite{deepseekmath} with $32$-GPU expert parallelism via DeepEP V1 alongside NCCL collectives.
Following standard colocated setups~\cite{torchmemorysaver}, we offload inactive model weights and optimizer states to host DRAM across phase switches.
During rollout, SGLang pre-captures decode CUDA Graphs and allocates the remaining HBM budget to the KV cache.
We report \emph{end-to-end throughput} in tokens per second, defined as consumed training tokens divided by total step time.

\noindent\textbf{Throughput across MoE models.}
Figure~\ref{fig:e2e_4models} evaluates four MoE models, each generating $1{,}024$ trajectories per step ($128$ prompts $\times 8$ responses). The configurations are Qwen3-30B at $16$K max length (rollout TP1, training TP2PP1), GLM-4.5-106B and Qwen3.5-122B at $32$K (rollout TP4, training TP2PP1), and Qwen3-235B at $32$K (rollout TP8, training TP4PP2).
\subsysB{} outperforms all baselines across every model, achieving $1.25\times$ to $1.76\times$ the throughput of \emph{No-Offload}.
\emph{Upstream NCCL} yields virtually no gain because it frees only intra-node two-sided buffers while leaving cross-node RDMA and one-sided MoE memory pinned.
\emph{Full Teardown} reclaims all inactive communication HBM, but incurs fixed per-step overhead from communicator rebuild and CUDA Graph recapture. On models with shorter iterations (Qwen3-30B to Qwen3.5-122B), this switching overhead outweighs compute savings and degrades throughput below \emph{No-Offload} ($0.80\times$--$0.96\times$). Even on Qwen3-235B, it still erodes part of the speedup.
\subsysB{} instead reclaims the same memory in place with minimal switching overhead, achieving larger speedups under tighter rollout KV budgets.

\noindent\textbf{Sensitivity to RL settings and workloads.}
Figure~\ref{fig:e2e_qwen122b_settings} evaluates Qwen3.5-122B with rollout TP4 across four single-turn CoT settings and a multi-turn agent workload on BFCL-v3~\cite{bfcl}. Each CoT step runs $20$ prompts with $4$ responses, while the agent workload uses $64$K max length, training TP2PP1, and $88$ prompts with $4$ responses each across up to $6$ tool-interaction turns.
Doubling CoT length from $32$K (CoT-1/CoT-3) to $64$K (CoT-2/CoT-4) reduces baseline decoding concurrency and forces rollout to finish in more decoding rounds.
\emph{Upstream NCCL} cannot fit even one extra sequence and slightly degrades CoT-1 due to transition overhead.

Full offloading expands KV capacity to serve more concurrent sequences and complete rollout in fewer rounds. At $32$K, the saved rollout time barely matches \emph{Full Teardown}'s fixed rebuild cost. 
At $64$K, longer rollouts yield larger absolute time savings that outweigh this fixed switching overhead and widen \subsysB{}'s speedup to $1.43\times$.
Switching training from TP2PP1 (CoT-1/CoT-2) to TP1PP2 (CoT-3/CoT-4) trades faster training compute for heavier cross-stage weight resharding into rollout TP4. 
In CoT-4, freeing a small amount of TP state also lets rollout fit enough concurrent sequences to avoid an extra decoding round.

In \emph{Multi-turn Agent}, \subsysB{} reaches a $2.49\times$ speedup over \emph{No-Offload}, with \emph{Full Teardown} achieving nearly the same throughput.
Multi-turn tool interactions accumulate long contexts across turns. Reclaiming pinned communication HBM therefore accelerates both phases by raising rollout KV concurrency and avoiding full activation recomputation during training. Moreover, generating far more tokens per step stretches each iteration to several minutes. This long step time amortizes fixed per-step costs such as weight synchronization, so the dual-phase gains translate directly into end-to-end speedup. It also shrinks \emph{Full Teardown}'s rebuild and graph-recapture overhead to a negligible share of step time, letting \emph{Full Teardown} closely match \subsysB{}.

\begin{figure}[t]
  \centering
  \includegraphics[width=0.999\linewidth]{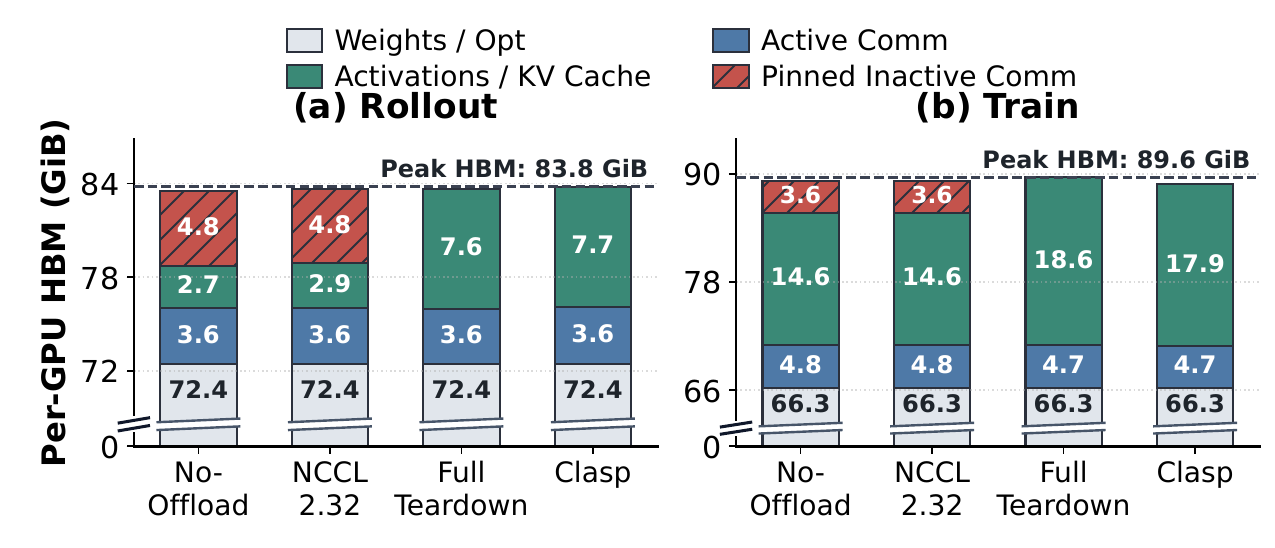}
  \vspace{-7mm}
  \caption{Per-GPU peak HBM breakdown of Qwen3.5-122B (CoT-2) during (a)~rollout and (b)~training.}
  \label{fig:e2e_qwen122b_hbm}
\end{figure}

\begin{figure}[t]
  \centering
    \vspace{-5mm}
  \includegraphics[width=0.999\linewidth]{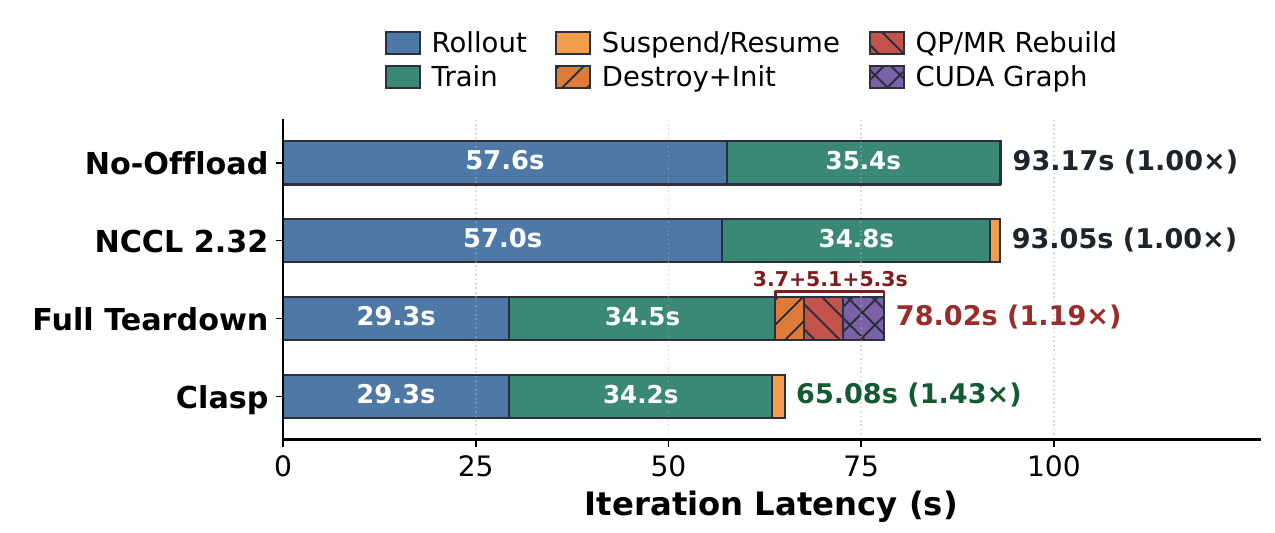}
  \vspace{-6mm}
  \caption{Latency breakdown of Qwen3.5-122B (CoT-2).}
  \label{fig:e2e_qwen122b_latency}
\end{figure}

\noindent\textbf{Memory and latency breakdown.}
Figures~\ref{fig:e2e_qwen122b_hbm} and~\ref{fig:e2e_qwen122b_latency} show the breakdown of per-GPU peak HBM and iteration latency on Qwen3.5-122B under CoT-2.
During rollout in Figure~\ref{fig:e2e_qwen122b_hbm}a, cross-node RDMA and one-sided MoE buffers consume over $60\%$ of the HBM otherwise available for KV caching under \emph{No-Offload} and \emph{Upstream NCCL}.
Reclaiming these buffers nearly triples KV capacity and halves the number of decoding rounds.
During training in Figure~\ref{fig:e2e_qwen122b_hbm}b, freeing rollout buffers expands activation headroom and shifts recomputation from full to selective.
As shown in Figure~\ref{fig:e2e_qwen122b_latency}, both full-offload schemes reduce rollout and training time similarly. However, \emph{Full Teardown} loses nearly half of its compute savings to communicator rebuild and CUDA Graph recapture, while \subsysB{} cuts switching time from $14.1$~s to $1.6$~s.

\subsection{Microbenchmarks}
\label{sec:eval-micro}

\begin{figure}[t]
  \centering
  \includegraphics[width=0.99\linewidth]{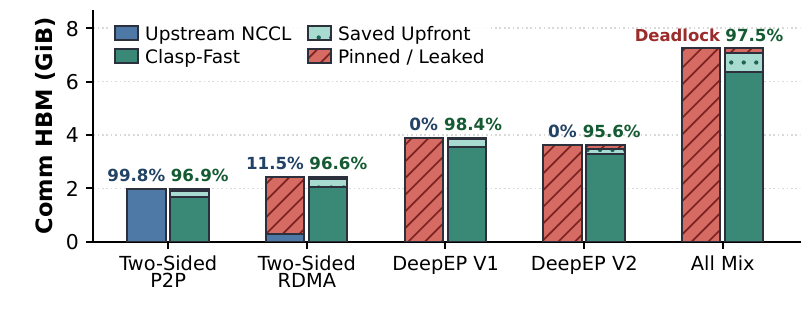}
  \vspace{-4mm}
  \caption{Per-GPU communication HBM reclaimed vs.\ pinned/leaked across five communication configurations.}
  \label{fig:micro_4groups_mem}
\end{figure}

\begin{figure}[t]
  \centering
  \includegraphics[width=0.99\linewidth]{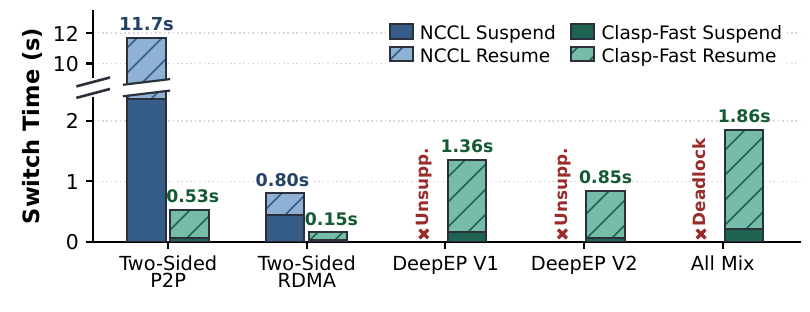}
  \vspace{-4mm}
  \caption{Stacked suspend and resume latency across the five communication configurations.}
  \label{fig:micro_4groups_lat}
\end{figure}

We compare \subsysB{} against \emph{Upstream NCCL} across five communication configurations, excluding one-time CUDA context and kernel-module memory.
Figures~\ref{fig:micro_4groups_mem} and~\ref{fig:micro_4groups_lat} show that, on intra-node NVLink subgroups (\emph{Two-Sided P2P}), both systems release ring buffers, but \emph{Upstream NCCL} takes $11.7$~s as suspend copies them to host memory and resume remaps hundreds of chunks one by one across local GPUs.
On cross-node RoCEv2 subgroups (\emph{Two-Sided RDMA}), \emph{Upstream NCCL} completes in $0.80$~s only because it keeps NIC-registered channel buffers pinned, freeing just unregistered local buffers.
It also cannot offload one-sided MoE heaps in DeepEP V1 (NVSHMEM) or V2 (NCCL GIN). Across ten orthogonal $5$D-parallel NCCL communicators with DeepEP V1 (\emph{All Mix}), it deadlocks because sequential per-communicator suspend calls block ranks on conflicting subgroup barriers.
By contrast, \subsysB{} frees over $95\%$ of baseline communication HBM across all settings via upfront alignment savings and suspend offloading, leaving only minor unmanaged runtime queues, such as NCCL work FIFOs and DeepEP V2's internal GIN queues.
Zero-copy scratch discard and bulk remapping with overlapped GPU--NIC execution cut two-sided switching time by up to $21.8\times$, while fused multi-pool synchronization switches \emph{All Mix} without deadlock at latency close to standalone DeepEP V1.

\subsection{System Overhead}
\label{sec:eval-overhead}

\begin{table}[t]
  \centering
  \caption{Data-plane performance on NCCL AllReduce and DeepEP before and after a suspend/resume cycle.}
  \vspace{-4mm}
  \label{tab:dataplane_parity_32gpu}
  \small
  \setlength{\tabcolsep}{4.5pt}
  \begin{tabular}{@{}lrrr@{}}
    \toprule
    \textbf{Workload} &
    \textbf{Native} &
    \begin{tabular}[c]{@{}r@{}}\textbf{Clasp-Fast}\\\textbf{(Steady)}\end{tabular} &
    \begin{tabular}[c]{@{}r@{}}\textbf{Clasp-Fast}\\\textbf{(Post-Res)}\end{tabular} \\
    \midrule
    \multicolumn{4}{@{}l@{}}{\textit{NCCL AllReduce BusBW (GB/s) $\uparrow$}} \\
    1\,MB          & 17.45  & 17.62 {\scriptsize ($+$1.0\%)}  & 17.60 {\scriptsize ($+$0.9\%)}  \\
    8\,MB          & 62.25  & 62.46 {\scriptsize ($+$0.3\%)}  & 62.13 {\scriptsize ($-$0.2\%)}  \\
    32\,MB         & 152.25 & 151.26 {\scriptsize ($-$0.7\%)} & 149.76 {\scriptsize ($-$1.6\%)} \\
    128\,MB        & 221.00 & 219.80 {\scriptsize ($-$0.5\%)} & 219.28 {\scriptsize ($-$0.8\%)} \\
    512\,MB        & 266.25 & 270.85 {\scriptsize ($+$1.7\%)} & 271.30 {\scriptsize ($+$1.9\%)} \\
    \midrule
    \multicolumn{4}{@{}l@{}}{\textit{DeepEP V1 Dispatch+Combine Latency (ms) $\downarrow$}} \\
    512\,tok/rank  & 0.73   & 0.74 {\scriptsize ($+$0.7\%)}   & 0.74 {\scriptsize ($+$0.8\%)}   \\
    2048\,tok/rank & 1.82   & 1.83 {\scriptsize ($+$0.2\%)}   & 1.83 {\scriptsize ($+$0.3\%)}   \\
    4096\,tok/rank & 3.64   & 3.71 {\scriptsize ($+$1.8\%)}   & 3.66 {\scriptsize ($+$0.7\%)}   \\
    \midrule
    \multicolumn{4}{@{}l@{}}{\textit{DeepEP V2 Dispatch+Combine Latency (ms) $\downarrow$}} \\
    512\,tok/rank  & 0.70   & 0.70 {\scriptsize ($+$0.7\%)}   & 0.71 {\scriptsize ($+$1.3\%)}   \\
    2048\,tok/rank & 2.14   & 2.14 {\scriptsize ($+$0.3\%)}   & 2.14 {\scriptsize ($+$0.3\%)}   \\
    4096\,tok/rank & 3.96   & 3.97 {\scriptsize ($+$0.1\%)}   & 3.97 {\scriptsize ($+$0.1\%)}   \\
    \bottomrule
  \end{tabular}
\end{table}

\begin{table}[t]
\centering
\caption{Per-GPU management overhead and resource usage (\texttt{--}: transition-only metrics).}
\vspace{-4mm}
\label{tab:clasp-overhead}
\small
\setlength{\tabcolsep}{5pt}
\begin{tabular}{@{}lrr@{}}
\toprule
\textbf{Metric (per GPU)} & \textbf{Native} & \textbf{Clasp-Fast} \\
\midrule
Pool \& VMM alloc descriptors (KB)        & 0.00     & 131.20 \\
RDMA MR slot descriptors (KB)             & 0.00     & 196.50 \\
Total CPU metadata heap (KB)              & 0.00     & 327.70 \\
Active GPU DMA-BUF leaf MRs (\#)          & 1,281    & 9 \\
Sleep-state GPU leaf MRs (\#)             & 1,281    & 0 \\
UMR QPs / Indirect MKeys (\#)             & 0 / 0    & 1 / 1 \\
Transition CPU time (ms/cycle)            & --       & 183.42 \\
\bottomrule
\end{tabular}
\end{table}

We next evaluate runtime and resource overheads.
As shown in Table~\ref{tab:dataplane_parity_32gpu}, \subsysB{} incurs virtually no data-plane overhead on NCCL AllReduce or DeepEP dispatch-and-combine.
Its performance matches unmodified Native execution within measurement noise both before switching (\emph{Steady}) and after resume (\emph{Post-Res}). This is because \sys{} stays off the critical data path and RNIC Indirect MKey translation runs at hardware line rate.

Table~\ref{tab:clasp-overhead} further audits per-GPU host, NIC, and transition resource usage across eight NCCL pools and one DeepEP V1 pool.
On the host, pool and MR descriptors consume under $330$~KB of CPU memory per GPU with zero background CPU activity during active compute.
On the RNIC, umbrella MR reuse consolidates active \code{dma-buf} leaf MRs by over two orders of magnitude and reduces them to zero while suspended. This preserves NIC translation-cache locality across remappings while adding only a single local UMR QP and Indirect MKey for the symmetric heap.
During resume, \subsysB{} clears each SuperSlab with one asynchronous GPU memset and avoids bulk host-to-device copies by zero-filling scratch buffers, achieving low per-cycle host CPU time.

\subsection{Ablation Study}
\label{sec:eval-ablation}

\begin{figure}[t]
  \centering
  \includegraphics[width=0.999\linewidth]{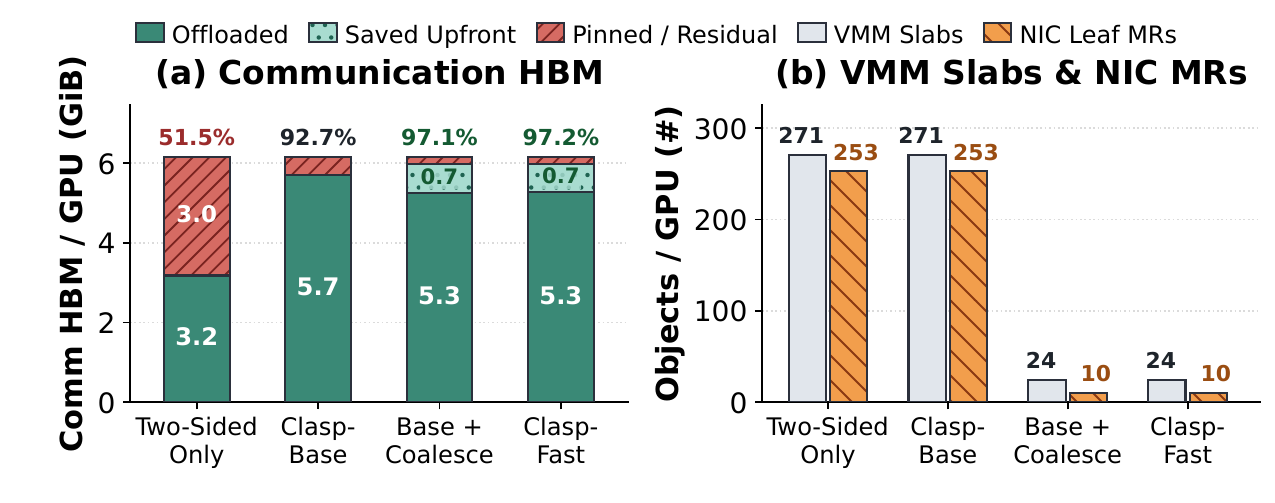}
  \vspace{-8mm}
  \caption{Component ablation of \sys{}: (a)~per-GPU communication HBM breakdown and (b)~per-GPU VMM slabs and active NIC leaf MRs.}
  \label{fig:ablation_32gpu_ab}
\end{figure}

\begin{figure}[t]
  \centering
  \includegraphics[width=0.999\linewidth]{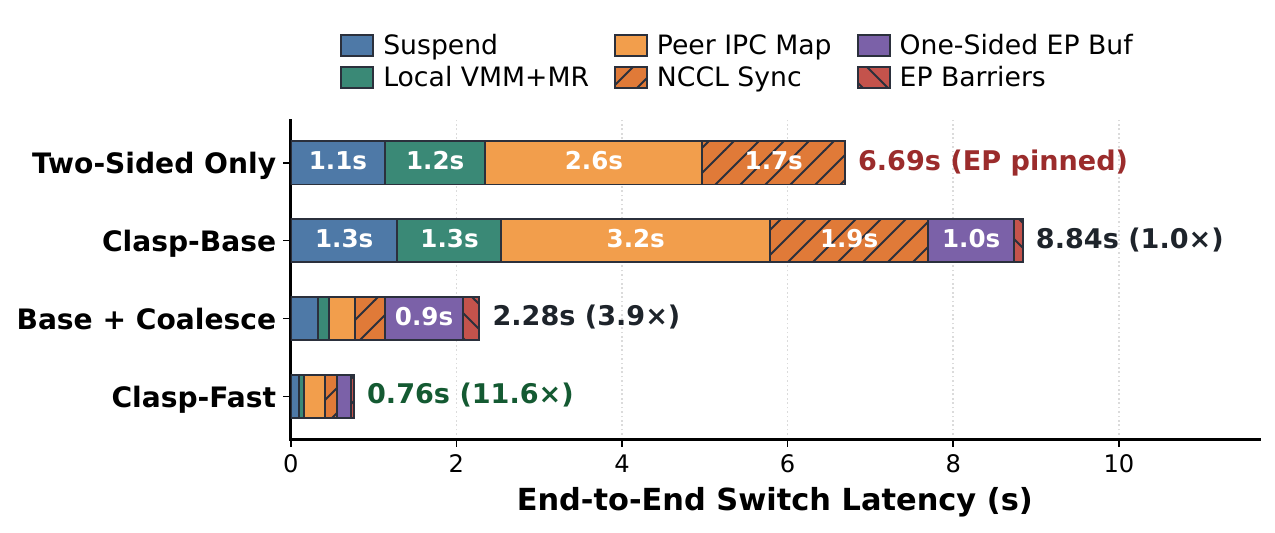}
  \vspace{-4mm}
  \caption{Switch stage latency breakdown across the four ablation configurations.}
  \label{fig:ablation_32gpu_c}
\end{figure}

To isolate each design component, we incrementally enable \sys{}'s mechanisms on a $5$D-parallel stack of ten NCCL communicators and one DeepEP V1 pool with 512 MB NVLink and 1 GB RDMA buffers per GPU.
As shown in Figure~\ref{fig:ablation_32gpu_ab}a, \emph{Two-Sided Only} reclaims NCCL buffers but leaves the one-sided MoE heap pinned, stranding roughly half of communication HBM.
\subsysA{} supports one-sided mode to reclaim this symmetric heap, yet managing hundreds of buffers individually stretches switching time to 8.84 s, as shown in Figures~\ref{fig:ablation_32gpu_ab}b and~\ref{fig:ablation_32gpu_c}.
Three factors drive this latency. Concurrent intra-node peer remappings contend on GPU-driver locks. Per-buffer host backups and NIC registrations incur repeated transfers and syscalls, and sequential communicator switches repeat per-communicator barriers.

Enabling contiguous placement with SuperSlab and umbrella MR coalescing (\emph{Base + Coalesce}) removes these two-sided bottlenecks.
Packing small control objects cuts active HBM by $0.7$~GiB upfront; combined with $5.3$~GiB offloaded on suspend, this frees $97.1\%$ of baseline communication HBM (up from $92.7\%$), while bulk resume cuts VMM slabs and NIC leaf MRs by over an order of magnitude for a $3.9\times$ speedup.
However, restoring the one-sided DeepEP buffer barely speeds up, since its two large heaps leave little to coalesce, and GPU zero-filling, per-connection NIC
registrations, and pool barriers still run serially.
Finally, \subsysB{} adds overlapped scheduling and multi-pool fusion, cutting switching time to $0.76$~s ($11.6\times$ over \subsysA{}).

\subsection{Scalability and Hardware Fencing}
\label{sec:eval-scale-fence}

\begin{figure}[t]
  \centering
  \includegraphics[width=0.96\linewidth]{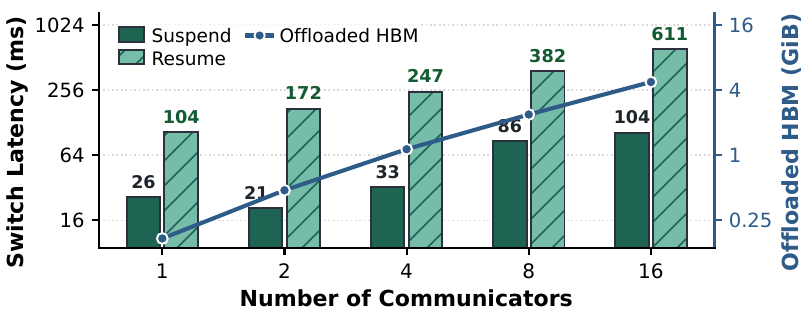}
  \vspace{-2mm}
  \caption{Suspend/resume latency and per-GPU offloaded HBM across 1--16 concurrent NCCL communicators.}
  \label{fig:k_scaling_32gpu}
\end{figure}

\begin{figure}[t]
  \centering
  \includegraphics[width=0.99\linewidth]{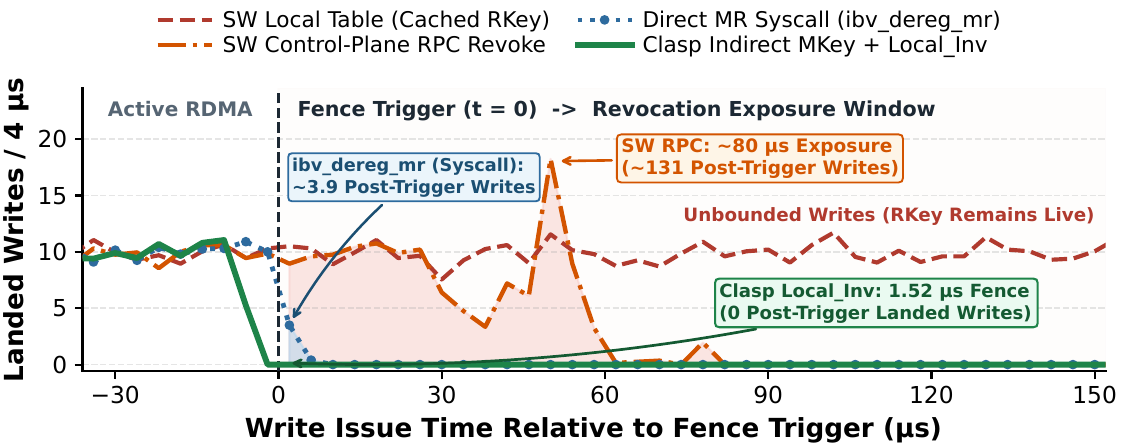}
  \caption{Landed RDMA writes by issue time around the fence trigger ($t = 0$) under fault-injected traffic.}
  \label{fig:hw_fencing}
\end{figure}

\noindent\textbf{Communicator scalability.}
To validate \sys{}'s practicality for large-scale RL deployments, we scale concurrent communicators per GPU from $1$ to $16$.
As shown in Figure~\ref{fig:k_scaling_32gpu}, offloaded HBM per GPU grows from $0.17$ to $4.8$~GiB across this $16\times$ increase, whereas \subsysB{}'s suspend and resume latencies rise by only $4.0\times$ and $5.9\times$.
Multi-pool batching achieves this sub-linear scaling by paying cluster-wide synchronization and device-quiescence costs once per transition, leaving only bulk memory remapping, zeroing, and NIC registration to grow with the reclaimed HBM volume.

\noindent\textbf{Hardware fencing.}
During normal phase switches, \sys{} quiesces communication groups beforehand so no transfers hit invalidated keys and RC queue pairs remain intact for local UMR rebinding on resume.
To evaluate fail-stop revocation speed against an unquiesced or buggy peer, 
we inject continuous pipelined one-sided RDMA writes with staggered bursts from a remote node while the target triggers revocation at $t=0$, as shown in Figure~\ref{fig:hw_fencing}. Clearing only a local software table leaves the RNIC key live.
Cross-node RPC revocation exposes an ${\sim}80\,\mu$s round-trip window and admits ${\sim}131$ post-trigger writes, while kernel-level \code{ibv\_dereg\_mr} still admits ${\sim}3.9$ post-trigger writes during syscall teardown.
By contrast, posting \code{Local\_Inv} on the local UMR loopback QP disables the Stage~1 Indirect MKey in RNIC hardware with a median latency of $1.52\,\mu$s. 
It admits zero post-trigger writes, even intercepting in-flight writes queued before $t=0$, and faults the offending RC connections to enforce fail-stop PCIe isolation.

\section{Discussion}

\noindent\textbf{Beyond colocated RL.}
\sys{} may also benefit emerging elastic RL architectures.
Static disaggregated deployments dedicate separate GPU pools to rollout and training~\cite{areal,laminar}.
Recent systems explore dynamic GPU reallocation between the two phases as workload demands change~\cite{dynarl,pivotrl,tan2026dyna,chen2026libra,qu2026pacemaker}.
When GPU roles change, \sys{} could reclaim memory from inactive communication groups and retain their state for future use.
Similar opportunities exist in elastic model serving~\cite{multiworld,fasteep} and GPU multiplexing~\cite{pipeswitch,muxserve,sirius,prism}.
In these systems, communication memory could be managed independently of workload and resource scheduling.

\noindent\textbf{Complementary memory optimizations.}
\sys{} complements existing techniques such as efficient KV cache management~\cite{vllm,vattention}, model state sharding and offloading~\cite{rajbhandari2021zero}, selective activation recomputation~\cite{korthikanti2023reducing}, and memory defragmentation~\cite{gmlake}.
These techniques improve memory efficiency, whereas \sys{} increases the memory available to the active workload.
The additional HBM provides greater flexibility in configuring rollout and training, including their parallelism strategies~\cite{narayanan2021efficient}.
The combined performance gains depend on the workload and its memory bottlenecks.

\noindent\textbf{Benefits and limitations.}
The benefits of \sys{} depend on the inactive communication memory footprint, memory pressure, and switching frequency.
Short reasoning tasks, small rollout batches, and frequent policy updates can lead to frequent phase transitions, making fast switching particularly valuable.
Longer execution phases amortize switching costs, but memory reclamation can still deliver substantial speedups under tight HBM budgets, as demonstrated by our multi-turn agent RL experiment.
Workloads with sufficient memory headroom may see limited gains.

\sys{} requires communication groups to be quiescent before suspension.
Integrating new communication libraries requires adapting their allocation and registration interfaces and identifying persistent state.
The current implementation uses GPU VMM and \code{dma-buf}-based RDMA Verbs and requires additional transport support for other fabrics (\emph{e.g.}, AWS EFA).
Unlike the two-sided mode, the current one-sided mode requires RNIC support for indirect memory keys and UMR.

\section{Related Work}

\noindent\textbf{RL system optimization.}
Recent RL systems optimize resource allocation and execution scheduling to improve end-to-end throughput~\cite{areal,laminar,rlinf,dynarl,pivotrl,tan2026dyna,chen2026libra,qu2026pacemaker}.
Other efforts optimize weight redistribution and synchronization between rollout and training~\cite{hybridflow,realhf,ye2026tensorhub}.
\sys{} addresses a complementary problem: managing the lifetime of communication memory across execution phases.

\noindent\textbf{GPU memory virtualization.}
Prior work uses GPU virtual memory to reduce fragmentation~\cite{gmlake}, manage KV caches~\cite{vattention}, and share memory among workloads~\cite{prism}.
Existing mechanisms also support the release and restoration of model-related memory~\cite{torchmemorysaver,vllmsleep,sglangrl}.
These mechanisms primarily manage GPU-side allocations and mappings.

AMem~\cite{amem} and native NCCL suspend/resume~\cite{nccl} extend memory reclamation to communication buffers while preserving communicators.
However, their reclamation coverage is limited by retained RDMA registrations.
FastEEP~\cite{fasteep} reclaims idle communication buffers during elastic expert-parallel serving while preserving their virtual addresses.
Its NIXL path still requires memory re-registration and connection re-establishment.
In contrast, \sys{} jointly virtualizes GPU memory and NIC resources.
This enables memory reclamation across collective and one-sided communication stacks while preserving existing communication state and captured CUDA Graphs.

\noindent\textbf{GPU sharing and context switching.}
Prior systems enable spatial and temporal GPU sharing~\cite{antman,muxserve,sirius}.
Other work supports efficient workload transitions through fast context switching~\cite{pipeswitch} and GPU checkpoint and restore~\cite{phoenixos,gcr}.
While these systems manage resources and execution state at the workload level, \sys{} focuses on the lifecycle of individual communication groups.
It allows communication memory to be reused independently of workload-level context switching.

\section{Conclusion}
In this paper, we present \sys{}, a system that lets colocated RL rollout and training phases reuse the GPU memory held by each other's idle communication buffers. It preserves buffer addresses and remote access keys so communication can resume without rebuilding the stack, and restores buffers in bulk to keep phase switches fast. Across the evaluated workloads, \sys{} delivers higher end-to-end RL throughput than representative baselines.

\newpage\clearpage
\bibliographystyle{abbrv}
\begin{small}
\bibliography{paper}
\end{small}

\end{document}